\documentclass[11pt,a4paper]{article}
\usepackage[a4paper, margin=2.5cm]{geometry}
\usepackage{amsmath,amssymb,amsthm}
\usepackage{hyperref}

\newtheorem{theorem}{Theorem}
\newtheorem{lemma}{Lemma}
\newtheorem{corollary}{Corollary}
\theoremstyle{definition}
\newtheorem{definition}{Definition}
\theoremstyle{remark}
\newtheorem{remark}{Remark}

\DeclareMathOperator{\ran}{ran}

\DeclareMathOperator{\supp}{supp}
\renewcommand{\Im}{\operatorname{Im}}

\title{Spectral Duality and the Smilansky Hypothesis for the Neumann Laplacian and the Dirac Operator}
\author{R. Shterenberg\\
\small University of Alabama at Birmingham, USA}
\date{}

\begin{document}

\maketitle

\begin{abstract}
We establish a real-energy operator-theoretic formulation of the Smilansky spectral duality hypothesis for the Neumann Laplacian and the Dirac operator across complementary interior and exterior domains in $\mathbb{R}^3$ (and $\mathbb{R}^d$, $d \ge 2$). Using Krein resolvent formulas, Plemelj asymptotics, Herglotz boundary trace operators, and a Schur-complement analysis of the Weyl/Neumann-to-Dirichlet denominator, we define quasi-zeros of the exterior $T$-matrix via boundary trace convergence and prove a two-sided equivalence: a real energy $\lambda_0 > 0$ (respectively $|\lambda_0| > m$) is an interior Neumann (respectively Dirac) eigenvalue of multiplicity $m$ if and only if it is a quasi-zero of multiplicity $m$ of the exterior $T$-matrix. Actual vector zeros of the $T$-matrix appear as the special case in which the boundary target subspace equals the Herglotz image of $\ker T$.
\end{abstract}

\section{Introduction: spectral duality and the Smilansky hypothesis}

In his seminal papers on potential theory, see \cite{Lyapunov1898,Lyapunov1902}, Lyapunov's reasoning is based on the duality between the integral equation of potential theory for the interior Dirichlet problem for the Laplace equation and the reciprocal equation for the exterior Neumann problem. This duality can be extended to boundary value problems for the Laplacian on manifolds in the corresponding spaces of cocycles. An intriguing duality between the interior and exterior spectral problems for the Helmholtz equation has a more subtle nature, because the spectrum of the exterior problem is continuous, while the spectrum of the interior problem is discrete. A surprising formulation of this spectral duality for the 2D Dirichlet Laplacian in mutually complementary connected domains $\Omega_{\mathrm{int}} \cup \Omega_{\mathrm{out}}$ was discovered and numerically confirmed by U.~Smilansky in the mid-1990s; see \cite{Doron,Dietz1993,Dietz1995,Smilansky1995}. This hypothesis was confirmed analytically for the two-dimensional Dirichlet Laplacian by Eckmann and Pillet in 1995 \cite{EckmannPillet1995}.

Subsequent literature has developed related but distinct notions of ``inside--outside duality'' in the context of inverse scattering (Kirsch, Lechleiter, and co-authors, 2013--2016 and later \cite{KirschLechleiter2013,LechleiterRennoch2015}), where the goal is the recovery of interior transmission eigenvalues from far-field data for inhomogeneous media. Those results do not address the classical Smilansky spectral duality for the Neumann Laplacian. The Dirac analogue---despite substantial recent progress on boundary triples, Krein resolvent formulas, and scattering theory for Dirac operators on domains and $\delta$-shell surfaces \cite{BehrndtHolzmannMas2020,BehrndtHolzmannMantilePosilicano2020}---has likewise remained open.

In the present paper we supply the proof of the real-energy Neumann version of the Smilansky hypothesis for the Laplacian in $\mathbb{R}^3$. The method, based on Neumann-to-Dirichlet (ND) maps, the Plemelj formula, and a Schur-complement analysis of the mid-factor appearing in the Krein formula, extends immediately to any dimension $d \ge 2$. We also establish the corresponding statement for the Dirac operator (and, more generally, for any first-order elliptic system whose square is a second-order elliptic operator possessing the unique-continuation property). Thus the approach yields spectral duality for a wide class of second-order and first-order elliptic operators on complementary domains in Euclidean space of arbitrary dimension.

Let $\Gamma$ be a smooth closed hypersurface (a zero-thickness smooth shell) dividing $\mathbb{R}^3$ into two connected domains $\Omega_{\mathrm{int}}$ and $\Omega_{\mathrm{out}} = \mathbb{R}^3 \setminus \overline{\Omega_{\mathrm{int}}}$ with common smooth boundary $\Gamma = \partial \Omega_{\mathrm{int}} = \partial \Omega_{\mathrm{out}}$, where $\Omega_{\mathrm{int}}$ is bounded. Consider the self-adjoint Neumann Laplacians $L_{\mathrm{int}}$ in $L_2(\Omega_{\mathrm{int}})$ and $L_{\mathrm{out}}$ in $L_2(\Omega_{\mathrm{out}})$ with homogeneous Neumann boundary conditions on $\Gamma$. The spectrum of $L_{\mathrm{int}}$ on the bounded domain $\Omega_{\mathrm{int}}$ is discrete, consisting of non-negative eigenvalues $0 = \lambda_0 < \lambda_1 \le \lambda_2 \le \dots \to \infty$, while that of $L_{\mathrm{out}}$ in $\Omega_{\mathrm{out}}$ is purely absolutely continuous and fills $[0, \infty)$. The generalized eigenfunctions of $L_{\mathrm{out}}$ are the scattered waves $\psi(x, \nu, p)$, $\lambda = p^2 > 0$, incident with incoming direction $\nu \in \Sigma$ (where $\Sigma = \mathbb{S}^2$ is the unit sphere), satisfying the Helmholtz equation
\begin{equation}\label{eq:helmholtz}
-\Delta \psi = p^2 \psi \quad \text{in } \Omega_{\mathrm{out}},
\end{equation}
the homogeneous Neumann boundary condition on the shell
\begin{equation}\label{eq:neumann_bc}
\left.\frac{\partial \psi}{\partial n}\right|_{\Gamma} = 0,
\end{equation}
and the outgoing asymptotic boundary condition at infinity (see \cite{Newton2002})
\begin{equation}\label{eq:asymptotic_a}
\psi(x, \nu, p) = e^{i p \langle x, \nu \rangle} - 2\pi^2 a(\omega, \nu, p) \frac{e^{i p |x|}}{|x|} + O\bigl(|x|^{-2}\bigr), \qquad x = |x|\omega \to \infty.
\end{equation}

Here the unit vector $\nu \in \Sigma$ indicates the propagation direction of the incident plane wave $\exp\bigl(i p [\langle x, \nu \rangle - t]\bigr)$, while the unit vector $\omega \in \Sigma$ indicates the observation direction of the outgoing spherical wave. In the physics literature, $a(\omega, \nu, p)$ is called the \emph{scattering amplitude}, and the corresponding integral operator on $L_2(\Sigma)$,
\begin{equation}\label{eq:T_def_a}
(T u)(\omega) = -i \pi p \int_{\Sigma} a(\omega, \nu, p) u(\nu) \, d\Sigma_\nu,
\end{equation}
is the $T$-matrix. In the mathematical scattering literature, the asymptotic \eqref{eq:asymptotic_a} is frequently written as
\[
\psi(x, \nu, p) = e^{i p \langle x, \nu \rangle} - f(\omega, \nu, p) \frac{e^{i p |x|}}{4\pi |x|} + O\bigl(|x|^{-2}\bigr), \qquad x = |x|\omega \to \infty,
\]
with $f(\omega, \nu, p) = 8\pi^3 a(\omega, \nu, p)$. In this paper we use both amplitudes, denoting them by $a$ and $f$ respectively; in terms of $f$, \eqref{eq:T_def_a} reads
\begin{equation}\label{eq:T_def_f}
(T u)(\omega) = -\frac{i p}{8\pi^2} \int_{\Sigma} f(\omega, \nu, p) u(\nu) \, d\Sigma_\nu.
\end{equation}
For each $p > 0$, the scattering matrix
\[
S(p) : u \mapsto u - i \pi p \int_{\Sigma} a(\omega, \nu, p) u(\nu) \, d\Sigma_\nu = (I + T(p))u
\]
is unitary in $L_2(\Sigma)$. The family of scattered waves $\{\psi(x, \nu, p) : \nu \in \Sigma,\, p > 0\}$ is complete and orthogonal in $L_2(\Omega_{\mathrm{out}})$ and provides the spectral resolution of the identity for $L_{\mathrm{out}}$:
\begin{equation}\label{eq:completeness}
\delta(x - y) = \frac{1}{8\pi^3} \int_0^\infty p^2 \, dp \int_{\Sigma} \psi(x, \nu, p)\overline{\psi(y, \nu, p)} \, d\Sigma_\nu,
\end{equation}
where $d\Sigma_\nu = \sin\theta \, d\theta \, d\varphi$ is the standard surface area element on $\Sigma$.

The authors of \cite{Dietz1995,EckmannPillet1995} formulated the Smilansky hypothesis concerning the duality between the spectrum of the interior Dirichlet Laplacian and the vector zeros (or quasi-zeros) $(p_0, e_0)$ of the scattering amplitude of the exterior Dirichlet problem. The hypothesis was verified numerically in \cite{Dietz1995} and proved analytically for two-dimensional Dirichlet Laplacians in \cite{EckmannPillet1995}.

In this paper we establish a two-sided real-energy operator-theoretic formulation of the Neumann version of the Smilansky hypothesis in $\mathbb{R}^3$ (and $\mathbb{R}^d$, $d \ge 2$) as well as its Dirac analogue. Defining $\lambda_0 = p_0^2 > 0$ to be a quasi-zero of multiplicity $m$ of $T(p_0)$ when there exists an $m$-dimensional boundary trace subspace $F \subset W_2^{1/2}(\Gamma)$ such that every $f \in F$ is the $W_2^{1/2}(\Gamma)$-limit of $J_{p_0} e_j(f)$ for a sequence $e_j(f) \in L_2(\Sigma)$ with $T(p_0) e_j(f) \to 0$, we prove that $\lambda_0 > 0$ is an eigenvalue of $L_{\mathrm{int}}$ of multiplicity $m$ if and only if $\lambda_0$ is a quasi-zero of $T(p_0)$ of multiplicity $m$ (and similarly for the Dirac operator at $|\lambda_0| > m$). Throughout, we regard the scattering matrix $S(p)$ and the $T$-matrix $T(p)$ as bounded (indeed, $T(p)$ is compact) operators on $L_2(\Sigma)$.

\section{Neumann-to-Dirichlet maps of the interior and exterior problems}

For the Neumann problem, we develop an approach based on an explicit representation of the scattering amplitude in terms of the Neumann-to-Dirichlet (ND) maps of the interior and exterior problems in $\Omega_{\mathrm{int}}$ and $\Omega_{\mathrm{out}}$, respectively; see \cite{Pavlov2001} and \cite{GesztesyMitreaZinchenko2009} for the general framework relating the scattering matrix to boundary-value operators.

Let $n$ denote the external unit normal vector on $\Gamma$. We will use the convention that $n$ is external to whatever region is considered. Thus, for $\Omega_{\mathrm{int}}$ and $\Omega_{\mathrm{out}}$, the vector $n$ will have opposite direction. For complex spectral parameter $\lambda = p^2 \in \mathbb{C} \setminus [0, \infty)$ with $\Im p > 0$ and boundary Neumann data $\rho_{\Gamma} \in W_2^{-1/2}(\Gamma)$ (in particular, $\rho_{\Gamma} \in L_2(\Gamma)$), there exists a unique variational solution $u \in W_2^1(\Omega_{\mathrm{out}})$ (locally in $W_2^{3/2}(\Omega_{\mathrm{out}})$ when $\rho_{\Gamma} \in L_2(\Gamma)$) of the exterior boundary value problem
\begin{equation}\label{eq:ext_bvp}
-\Delta u = p^2 u \quad \text{in } \Omega_{\mathrm{out}}, \qquad \left.\frac{\partial u}{\partial n}\right|_{\Gamma} = \rho_{\Gamma}, \qquad u(x, \lambda) = \int_{\Gamma} G_{\mathrm{out}}(x, y, \lambda) \rho_{\Gamma}(y) \, d\Gamma_y,
\end{equation}
where $G_{\mathrm{out}}(x, y, \lambda)$ is the Green function of the exterior Neumann Laplacian $L_{\mathrm{out}}$. By elliptic trace regularity, the Dirichlet trace $u|_{\Gamma}$ belongs to $W_2^{1/2}(\Gamma)$ for $\rho_{\Gamma} \in W_2^{-1/2}(\Gamma)$ (and to $W_2^1(\Gamma)$ for $\rho_{\Gamma} \in L_2(\Gamma)$). This defines the exterior Neumann-to-Dirichlet operator $Q_{\mathrm{out}}(\lambda) : W_2^{-1/2}(\Gamma) \to W_2^{1/2}(\Gamma)$:
\[
Q_{\mathrm{out}}(\lambda) : \left.\frac{\partial u}{\partial n}\right|_{\Gamma} \longmapsto u|_{\Gamma}, \qquad (Q_{\mathrm{out}}(\lambda)\rho)(\gamma) = \int_{\Gamma} G_{\mathrm{out}}(\gamma, \gamma', \lambda) \rho(\gamma') \, d\gamma', \quad \gamma \in \Gamma.
\]
Similarly, for $\lambda \in \mathbb{C} \setminus \sigma(L_{\mathrm{int}})$, solving $-\Delta v = \lambda v$ in $\Omega_{\mathrm{int}}$ with $\partial_n v|_{\Gamma} = \rho$ defines the interior Neumann-to-Dirichlet operator $Q_{\mathrm{int}}(\lambda) : W_2^{-1/2}(\Gamma) \to W_2^{1/2}(\Gamma)$:
\[
Q_{\mathrm{int}}(\lambda) : \left.\frac{\partial v}{\partial n}\right|_{\Gamma} \longmapsto v|_{\Gamma}, \qquad (Q_{\mathrm{int}}(\lambda)\rho)(\gamma) = \int_{\Gamma} G_{\mathrm{int}}(\gamma, \gamma', \lambda) \rho(\gamma') \, d\gamma', \quad \gamma \in \Gamma,
\]
where $G_{\mathrm{int}}(x, y, \lambda)$ is the Green function of $L_{\mathrm{int}}$. Restricted to $L_2(\Gamma)$, both $Q_{\mathrm{int}}(\lambda)$ and $Q_{\mathrm{out}}(\lambda)$ are compact operators in $L_2(\Gamma)$ (with smoothing order $1$, mapping $W_2^s(\Gamma) \to W_2^{s+1}(\Gamma)$ for all $s \in \mathbb{R}$ since $\Gamma$ is smooth).

In the 3D Smilansky setting, $\Omega_{\mathrm{int}} \cup \Gamma \cup \Omega_{\mathrm{out}} = \mathbb{R}^3$, and the free Laplacian $-\Delta$ on $\mathbb{R}^3$ has trivial scattering matrix $S_0 = I$ in $L_2(\Sigma)$. Applying the Krein-type matching formula from \cite{Pavlov2001}, Theorem~4.1, to the transmission problem across $\Gamma$ recovers the plane wave $e^{i p \langle x, \nu \rangle}$ from the exterior Neumann scattered wave $\psi_{\mathrm{out}}(x, \nu, p) \equiv \psi(x, \nu, p)$ via
\begin{equation}\label{eq:plane_wave_krein}
e^{i p \langle x, \nu \rangle} = \psi_{\mathrm{out}}(x, \nu, p) - \int_{\Gamma} G_{\mathrm{out}}(x, \gamma, \lambda) \bigl([Q_{\mathrm{int}}(\lambda) + Q_{\mathrm{out}}(\lambda)]^{-1} \psi_{\mathrm{out}}(\cdot, \nu, p)|_{\Gamma}\bigr)(\gamma) \, d\gamma, \qquad \lambda = p^2 + i0.
\end{equation}

\section{The Plemelj formula for the ND-map on the continuous spectrum}

In this section we establish the boundary behavior and imaginary part of $Q_{\mathrm{out}}(\lambda + i0)$ on the continuous spectrum $\lambda \in (0, \infty)$. The asymptotic expansions of the Green functions $G_{\mathrm{int}}$ and $G_{\mathrm{out}}$ near the diagonal $x \to y \in \Gamma$ are obtained by iterating the resolvent (Hilbert) identity. Indeed, fixing a large negative number $M < 0$, three iterations of the resolvent identity for $L_{\mathrm{int}}$ yield
\begin{equation}\label{eq:G_int_asymp}
\begin{aligned}
G_{\mathrm{int}}(x, y, \lambda) &= G_{\mathrm{int}}(x, y, M) + C_{\mathrm{int}}(x, y, M) + (\lambda - M)^3 \sum_{s=0}^{\infty} \frac{\psi_s(x)\overline{\psi_s(y)}}{(\lambda_s - \lambda)(\lambda_s - M)^3} \\
&= \frac{1}{2\pi |x - y|} + M_{\mathrm{int}}(x, y, \lambda) + \dots, \qquad x \to y \in \Gamma, \quad \lambda \notin \sigma(L_{\mathrm{int}}),
\end{aligned}
\end{equation}
where $\{\psi_s\}_{s=0}^\infty$ is an orthonormal eigenbasis of $L_{\mathrm{int}}$, $C_{\mathrm{int}}(x, y, M)$ is a smooth kernel on $\overline{\Omega_{\mathrm{int}}} \times \overline{\Omega_{\mathrm{int}}}$, $M_{\mathrm{int}}(x, y, \lambda)$ denotes the convergent spectral series
\[
M_{\mathrm{int}}(x, y, \lambda) := (\lambda - M)^3 \sum_{s=0}^{\infty} \frac{\psi_s(x)\overline{\psi_s(y)}}{(\lambda_s - \lambda)(\lambda_s - M)^3},
\]
and the dots stand for terms that remain bounded (and continuous) as $x \to y \in \Gamma$. (The factor $\frac{1}{2\pi |x - y|}$, twice the free-space fundamental solution $\frac{1}{4\pi |x - y|}$ of $-\Delta$ in $\mathbb{R}^3$, reflects the Neumann reflection singularity on the smooth boundary $\Gamma$.)

Similarly, iterating the resolvent identity for $L_{\mathrm{out}}$ and using the spectral representation \eqref{eq:completeness} gives, for $\Im \lambda \neq 0$,
\begin{equation}\label{eq:G_out_asymp}
\begin{aligned}
G_{\mathrm{out}}(x, y, \lambda) &= G_{\mathrm{out}}(x, y, M) + C_{\mathrm{out}}(x, y, M) \\
&\quad + (\lambda - M)^3 \frac{1}{8\pi^3} \int_0^\infty p^2 \, dp \int_{\Sigma} \frac{\psi(x, \nu, p)\overline{\psi(y, \nu, p)}}{(p^2 - \lambda)(p^2 - M)^3} \, d\Sigma_\nu \\
&= \frac{1}{2\pi |x - y|} + M_{\mathrm{out}}(x, y, \lambda) + \dots, \qquad x \to y \in \Gamma.
\end{aligned}
\end{equation}
The kernel $C_{\mathrm{out}}(x, y, M)$ is smooth on $\overline{\Omega_{\mathrm{out}}} \times \overline{\Omega_{\mathrm{out}}}$ (moreover, the cut-off resolvent of $L_{\mathrm{out}}$ admits a meromorphic continuation across $(0, \infty)$ onto the unphysical sheet; see \cite{LaxPhillips1967}). Taking the upper boundary limit $\lambda \to \lambda_0 + i0 = p_0^2 + i0$ ($p_0 > 0$) in \eqref{eq:G_out_asymp} via the Sokhotski--Plemelj formula yields
\begin{equation}\label{eq:plemelj}
\begin{aligned}
&\lim_{\varepsilon \downarrow 0} \frac{1}{8\pi^3} \int_0^\infty p^2 \, dp \int_{\Sigma} \frac{\psi(x, \nu, p)\overline{\psi(y, \nu, p)}}{(p^2 - (p_0^2 + i\varepsilon))(p^2 - M)^3} \, d\Sigma_\nu \\
&\qquad = \frac{i \pi p_0}{16\pi^3 (p_0^2 - M)^3} \int_{\Sigma} \psi(x, \nu, p_0)\overline{\psi(y, \nu, p_0)} \, d\Sigma_\nu \\
&\qquad\quad + \mathrm{V.P.} \frac{1}{8\pi^3} \int_0^\infty p^2 \, dp \int_{\Sigma} \frac{\psi(x, \nu, p)\overline{\psi(y, \nu, p)}}{(p^2 - p_0^2)(p^2 - M)^3} \, d\Sigma_\nu \\
&\qquad =: \frac{i \pi p_0}{2(p_0^2 - M)^3} \frac{\partial E}{\partial \lambda}(x, y; \lambda_0) + \frac{1}{(p_0^2 - M)^3} M_{\mathrm{VP}}(x, y, \lambda_0),
\end{aligned}
\end{equation}
where $\frac{\partial E}{\partial \lambda}(x, y; \lambda_0) = \frac{p_0}{8\pi^3} \int_{\Sigma} \psi(x, \nu, p_0)\overline{\psi(y, \nu, p_0)} \, d\Sigma_\nu$ is the kernel of the spectral measure derivative of $L_{\mathrm{out}}$. Combining \eqref{eq:G_out_asymp} and \eqref{eq:plemelj} gives the near-diagonal structure on the upper shore of the continuous spectrum:

\begin{lemma}\label{lem:G_out_limit}
For $\lambda = p^2 > 0$, the exterior Neumann Green function $G_{\mathrm{out}}(x, y, \lambda + i0)$ admits the representation, as $x \to y \in \Gamma$,
\[
G_{\mathrm{out}}(x, y, \lambda + i0) = \frac{1}{2\pi |x - y|} + C(y, M) + \frac{i \pi p}{2} \frac{\partial E}{\partial \lambda}(y, y; \lambda) + M_{\mathrm{VP}}(y, y, \lambda) + O(|x - y|\ln|x - y|),
\]
where $C(y, M)$ is smooth on $\Gamma$.
\end{lemma}

The imaginary part $\Im Q_{\mathrm{out}}(\lambda + i0) := \frac{1}{2i}\bigl(Q_{\mathrm{out}}(\lambda + i0) - Q_{\mathrm{out}}(\lambda + i0)^*\bigr)$ is non-negative on $L_2(\Gamma)$ (equivalently, $Q_{\mathrm{out}}(\lambda + i0)$ is dissipative for $\lambda = k^2 > 0$):
\begin{align*}
\Im Q_{\mathrm{out}}(\lambda + i0)(\gamma, \gamma') &= \frac{k}{16\pi^2} \int_{\Sigma} \psi(\gamma, \nu, k)\overline{\psi(\gamma', \nu, k)} \, d\Sigma_\nu.
\end{align*}
Let us introduce the Herglotz boundary trace operator $J_p : L_2(\Sigma) \to C^\infty(\Gamma) \subset W_2^s(\Gamma)$ (for any $s \in \mathbb{R}$) and its formal $L_2$-adjoint $J_p^+ : W_2^{-s}(\Gamma) \to L_2(\Sigma)$ defined by
\begin{equation}\label{eq:J_operators}
(J_p w)(\gamma) = \int_{\Sigma} \psi(\gamma, \nu, p) w(\nu) \, d\Sigma_\nu, \qquad (J_p^+ u)(\nu) = \int_{\Gamma} \overline{\psi(\gamma, \nu, p)} u(\gamma) \, d\Gamma_\gamma,
\end{equation}
where for $u \in W_2^{-s}(\Gamma)$ the integral is understood as the duality pairing $\langle u, \psi(\cdot, \nu, p)|_{\Gamma} \rangle_{W_2^{-s}(\Gamma), W_2^s(\Gamma)}$. In terms of \eqref{eq:J_operators}, we have
\begin{equation}\label{eq:ImQ_factor}
\Im Q_{\mathrm{out}}(\lambda + i0) = \frac{p}{16\pi^2} J_p J_p^+, \qquad \lambda = p^2 > 0.
\end{equation}

\begin{lemma}\label{lem:Jp_plus_inj}
For every $q > 0$ and every $s \in \mathbb{R}$, the operator $J_q^+ : W_2^{-s}(\Gamma) \to L_2(\Sigma)$ is injective: if $u \in W_2^{-s}(\Gamma)$ satisfies $J_q^+ u = 0$, then $u = 0$.
\end{lemma}

\begin{proof}
Set $v_p(\nu) := (J_p^+ u)(\nu)$ for $p > 0$ and $\nu \in \Sigma$. Because $\psi(\gamma, \nu, p)$ is real-analytic in $p > 0$ uniformly for $(\gamma, \nu) \in \Gamma \times \Sigma$, the function $p \mapsto v_p \in L_2(\Sigma)$ is smooth on $(0, \infty)$, and by assumption $v_q = 0$. Therefore $(p^2 - q^2)^{-1} v_p(\nu)$ has a removable singularity at $p = q$ and defines a smooth function of $p \in (0, \infty)$ with values in $L_2(\Sigma)$.

Consider the spectral wave-packet
\begin{equation}\label{eq:wavepacket_f}
f(x) := \frac{1}{8\pi^3} \int_0^\infty p^2 \, dp \int_{\Sigma} \frac{v_p(\nu)}{p^2 - q^2} \psi(x, \nu, p) \, d\Sigma_\nu, \qquad x \in \Omega_{\mathrm{out}}.
\end{equation}
Choosing a smooth cutoff $\chi \in C_c^\infty((0, \infty))$ with $\chi(p) = 1$ in a neighborhood of $p = q$, define
\[
f_\chi(x) := \frac{1}{8\pi^3} \int_0^\infty \chi(p) \frac{v_p(\nu)}{p^2 - q^2} \psi(x, \nu, p) \, p^2 \, dp \, d\Sigma_\nu.
\]
Since $p \mapsto \chi(p)\frac{v_p(\cdot)}{p^2 - q^2}$ belongs to $C_c^\infty((0, \infty); L_2(\Sigma))$, Plancherel's theorem for the generalized eigenfunction expansion \eqref{eq:completeness} implies $f_\chi \in L_2(\Omega_{\mathrm{out}})$. Moreover, in the sense of distributions on $\Omega_{\mathrm{out}}$,
\[
(-\Delta - q^2)f_\chi(x) = \frac{1}{8\pi^3} \int_0^\infty \chi(p) v_p(\nu) \psi(x, \nu, p) \, p^2 \, dp \, d\Sigma_\nu.
\]
Note that for any $\varphi \in C_c^\infty(\Omega_{\mathrm{out}})$,
\[
\frac{1}{8\pi^3} \int_0^\infty \int_{\Sigma} v_p(\nu) \langle \psi(\cdot, \nu, p), \varphi \rangle_{L_2(\Omega_{\mathrm{out}})} \, p^2 \, dp \, d\Sigma_\nu = \langle u, \varphi|_{\Gamma} \rangle = 0,
\]
because $\supp \varphi \subset \Omega_{\mathrm{out}}$ is disjoint from $\Gamma$. Hence $(-\Delta - q^2)f_\chi = -(-\Delta - q^2)f_{1-\chi}$ in $\Omega_{\mathrm{out}}$, where $f_{1-\chi}(x) := \frac{1}{8\pi^3} \int_0^\infty (1 - \chi(p)) \frac{v_p(\nu)}{p^2 - q^2} \psi(x, \nu, p) \, p^2 \, dp \, d\Sigma_\nu$ is well defined as a distribution on $\overline{\Omega_{\mathrm{out}}}$ (since $1 - \chi$ vanishes near $p = q$). Setting $f := f_\chi + f_{1-\chi}$ (equivalently, $f = (L_{\mathrm{out}} - q^2)^{-1} \delta_\Gamma u$ where the pole at $q^2$ cancels because $v_q = 0$), we obtain $(-\Delta - q^2)f = 0$ in $\Omega_{\mathrm{out}}$ and $\partial_n f|_{\Gamma} = u$ in $W_2^{-s}(\Gamma)$.

Outside a sufficiently large ball $B_R(0) \supset \overline{\Omega_{\mathrm{int}}}$, expanding $f$ in spherical harmonics $Y_{\ell m}(\omega)$ on spheres $|x| = r > R$ yields radial coefficients $f_{\ell m}(r)$ satisfying the spherical Bessel ODE $-f_{\ell m}'' - \frac{2}{r}f_{\ell m}' + \frac{\ell(\ell+1)}{r^2}f_{\ell m} = q^2 f_{\ell m}$ with $f_{\ell m} \in L_2((R, \infty), r^2 \, dr)$. Because no nontrivial linear combination of spherical Hankel functions $h_\ell^{(1)}(qr), h_\ell^{(2)}(qr)$ belongs to $L_2((R, \infty), r^2 \, dr)$ for $q > 0$ (Rellich's theorem), $f_{\ell m} \equiv 0$ for all $\ell, m$, so $f \equiv 0$ on $\mathbb{R}^3 \setminus B_R(0)$. By elliptic regularity in $\Omega_{\mathrm{out}}$ and unique continuation for $-\Delta - q^2$ up to the smooth boundary $\Gamma$, $f \equiv 0$ in $\Omega_{\mathrm{out}}$. Consequently $u = \partial_n f|_{\Gamma} = 0$.
\end{proof}

\begin{lemma}\label{lem:Jq_inj}
For every $q > 0$, the Herglotz trace operator $J_q : L_2(\Sigma) \to C^\infty(\Gamma)$ is injective: if $w \in L_2(\Sigma)$ satisfies $J_q w = 0$, then $w = 0$.
\end{lemma}

\begin{proof}
Consider the exterior Herglotz wave function
\[
f(x) := (H_q w)(x) := \int_{\Sigma} \psi(x, \nu, q) w(\nu) \, d\Sigma_\nu, \qquad x \in \Omega_{\mathrm{out}}.
\]
By \eqref{eq:helmholtz}--\eqref{eq:neumann_bc}, $f \in C^\infty(\overline{\Omega_{\mathrm{out}}})$ solves
\[
(-\Delta - q^2)f = 0 \quad \text{in } \Omega_{\mathrm{out}}, \qquad \left.\frac{\partial f}{\partial n}\right|_{\Gamma} = 0.
\]
By hypothesis, $f|_{\Gamma} = J_q w = 0$. Since both the Dirichlet and Neumann traces of $f$ vanish on $\Gamma$, unique continuation for the Helmholtz equation forces $f \equiv 0$ in $\Omega_{\mathrm{out}}$.

Using the asymptotic behavior of the exterior Herglotz wave function at infinity (see \cite{Newton2002}, Chapter~10, or \cite{KirschLechleiter2013}), as $r = |x| \to \infty$, stationary phase applied to the plane-wave part $e^{i q \langle x, \nu \rangle}$ of $\psi(x, \nu, q)$ in \eqref{eq:asymptotic_a} yields, in the sense of $L_2(\Sigma)$ on spheres of radius $r \to \infty$,
\[
f(r\omega) = \frac{2\pi}{i q r} \Bigl( e^{i q r} (S(q) w)(\omega) - e^{-i q r} w(-\omega) \Bigr) + O\bigl(r^{-2}\bigr).
\]
Since $f \equiv 0$ in $\Omega_{\mathrm{out}}$, the coefficient of $e^{-i q r}/r$ vanishes in $L_2(\Sigma)$, which gives $w(-\omega) = 0$ for almost every $\omega \in \Sigma$, hence $w = 0$.
\end{proof}

\begin{corollary}\label{cor:ImQ_inj}
For every $\lambda = p^2 > 0$, the imaginary part $\Im Q_{\mathrm{out}}(\lambda + i0) : W_2^{-1/2}(\Gamma) \to W_2^{1/2}(\Gamma)$ (and on $L_2(\Gamma)$) is strictly positive and injective: $\Im Q_{\mathrm{out}}(\lambda + i0) u = 0$ implies $u = 0$. Consequently, $Q_{\mathrm{out}}(\lambda + i0) : W_2^{-1/2}(\Gamma) \to W_2^{1/2}(\Gamma)$ is boundedly invertible for every $\lambda > 0$.
\end{corollary}

\begin{proof}
By \eqref{eq:ImQ_factor}, $\langle \Im Q_{\mathrm{out}}(\lambda + i0) u, u \rangle_{W_2^{1/2}(\Gamma), W_2^{-1/2}(\Gamma)} = \frac{p}{16\pi^2} \|J_p^+ u\|_{L_2(\Sigma)}^2 \ge 0$, and equality holds if and only if $J_p^+ u = 0$, which by Lemma~\ref{lem:Jp_plus_inj} implies $u = 0$.

For any $\lambda = p^2 > 0$, $Q_{\mathrm{out}}(\lambda + i0) : W_2^{-1/2}(\Gamma) \to W_2^{1/2}(\Gamma)$ is a Fredholm operator of index zero (it differs from the positive-definite elliptic ND-map $Q_{\mathrm{out}}(-1) : W_2^{-1/2}(\Gamma) \to W_2^{1/2}(\Gamma)$ by a compact operator of order $-2$, as seen from \eqref{eq:G_out_asymp}). If $Q_{\mathrm{out}}(\lambda + i0) u = 0$ for some $u \in W_2^{-1/2}(\Gamma)$, then taking the imaginary part of $\langle Q_{\mathrm{out}}(\lambda + i0) u, u \rangle = 0$ gives $\langle \Im Q_{\mathrm{out}}(\lambda + i0) u, u \rangle = 0$, hence $u = 0$ by injectivity of $\Im Q_{\mathrm{out}}(\lambda + i0)$. By the Fredholm alternative, $Q_{\mathrm{out}}(\lambda + i0) : W_2^{-1/2}(\Gamma) \to W_2^{1/2}(\Gamma)$ is boundedly invertible; its inverse is the exterior Dirichlet-to-Neumann (DN) map at energy $\lambda + i0$.
\end{proof}

By the far-field asymptotic of the exterior Neumann Green function as $x = |x|\omega \to \infty$ ($\Im p \ge 0$),
\[
G_{\mathrm{out}}(x, \gamma, p^2 + i0) = \frac{e^{i p |x|}}{4\pi |x|} \psi(\gamma, -\omega, p) + O\bigl(|x|^{-2}\bigr),
\]
together with reciprocity $\psi(\gamma, -\omega, p) = \overline{\psi(\gamma, \omega, p)}$ when $\psi$ is normalized by incoming/outgoing waves (more precisely, $\psi_{\mathrm{out}}^{(-)}(x, \omega, p) = \overline{\psi_{\mathrm{out}}^{(+)}(x, -\omega, p)}$), inserting \eqref{eq:plane_wave_krein} into the asymptotic \eqref{eq:asymptotic_a} yields (see \cite{Pavlov2001}) the exact representation of the exterior scattering amplitude:
\begin{equation}\label{eq:a_formula_kernel}
a(\omega, \nu, p) = -\frac{1}{8\pi^3} \int_{\Gamma} \int_{\Gamma} \overline{\psi(\gamma, \omega, p)} \, [Q_{\mathrm{int}}(\lambda) + Q_{\mathrm{out}}(\lambda + i0)]^{-1}(\gamma, \gamma') \, \psi(\gamma', \nu, p) \, d\gamma \, d\gamma', \qquad \lambda = p^2.
\end{equation}

\begin{remark}[On differential orders and compactness]\label{rem:diff_orders}
For each fixed $p > 0$, the scattered waves $\psi(\cdot, \nu, p)$ are smooth on $\overline{\Omega_{\mathrm{out}}}$, so the integral operators $J_p$ and $J_p^+$ have $C^\infty$ kernels and map every Sobolev space $W_2^s(\Gamma)$ continuously into $L_2(\Sigma)$ (respectively $L_2(\Sigma)$ into $W_2^s(\Gamma)$). Although the mid-factor $[Q_{\mathrm{int}}(\lambda) + Q_{\mathrm{out}}(\lambda + i0)]^{-1}$ is a pseudodifferential operator of order $+1$ mapping $W_2^{1/2}(\Gamma) \to W_2^{-1/2}(\Gamma)$ (and $W_2^{3/2}(\Gamma) \to W_2^{1/2}(\Gamma)$), its composition on both sides with the smoothing operators $J_p^+$ and $J_p$ produces a trace-class (hence compact) $T$-matrix $T(p)$ on $L_2(\Sigma)$, consistent with the unitarity of $S(p) = I + T(p)$.
\end{remark}

\section{Scattering matrix via the Neumann-to-Dirichlet map}

We recall the resolvent-based representations of the Dirichlet-to-Neumann and Neumann-to-Dirichlet maps from \cite{Pavlov2001,GesztesyMitreaZinchenko2009}.

\begin{theorem}[\cite{Pavlov2001}]\label{thm:pavlov_dn_nd}
Let $\Omega_{\mathrm{int}} \subset \mathbb{R}^3$ be a bounded domain with smooth boundary $\Gamma = \partial\Omega_{\mathrm{int}}$, and fix $M < 0$. On the resolvent set $\mathbb{C} \setminus \sigma(L_{\mathrm{int}})$ of the interior Neumann Laplacian $L_{\mathrm{int}}$, the interior ND-map $Q_{\mathrm{int}}(\lambda) : W_2^{-1/2}(\Gamma) \to W_2^{1/2}(\Gamma)$ admits the representation
\begin{equation}\label{eq:nd_int_rep}
Q_{\mathrm{int}}(\lambda) = Q_{\mathrm{int}}(M) + (\lambda - M) Q_{\mathrm{int}}(M)^* Q_{\mathrm{int}}(M) + (\lambda - M)^2 \gamma_{\mathrm{int}}(M)^* R_{\mathrm{int}}(\lambda) \gamma_{\mathrm{int}}(M),
\end{equation}
where $R_{\mathrm{int}}(\lambda) = (L_{\mathrm{int}} - \lambda)^{-1}$ is the resolvent of $L_{\mathrm{int}}$ and $\gamma_{\mathrm{int}}(M) : W_2^{-1/2}(\Gamma) \to L_2(\Omega_{\mathrm{int}})$ is the Neumann-to-interior Poisson operator $\gamma_{\mathrm{int}}(M)\rho = \int_{\Gamma} G_{\mathrm{int}}(\cdot, \gamma, M)\rho(\gamma)\,d\gamma$. In particular, the meromorphic part has the spectral expansion
\begin{equation}\label{eq:nd_int_series}
[\gamma_{\mathrm{int}}(M)^* R_{\mathrm{int}}(\lambda) \gamma_{\mathrm{int}}(M)](\gamma, \gamma') = \sum_{s=0}^{\infty} \frac{\psi_s(\gamma)\overline{\psi_s(\gamma')}}{(\lambda_s - M)^2 (\lambda_s - \lambda)},
\end{equation}
which defines a compact operator from $W_2^{-1/2}(\Gamma)$ to $W_2^{1/2}(\Gamma)$ (and on $L_2(\Gamma)$) for every $\lambda \notin \sigma(L_{\mathrm{int}})$.
\end{theorem}

An analogous representation holds for the exterior ND-map $Q_{\mathrm{out}}(\lambda)$ for $\lambda \in \mathbb{C} \setminus [0, \infty)$:
\begin{equation}\label{eq:nd_out_rep}
Q_{\mathrm{out}}(\lambda) = Q_{\mathrm{out}}(M) + (\lambda - M) \gamma_{\mathrm{out}}(M)^* \gamma_{\mathrm{out}}(M) + (\lambda - M)^2 \gamma_{\mathrm{out}}(M)^* R_{\mathrm{out}}(\lambda) \gamma_{\mathrm{out}}(M),
\end{equation}
where $R_{\mathrm{out}}(\lambda) = (L_{\mathrm{out}} - \lambda)^{-1}$ and $\gamma_{\mathrm{out}}(M)\rho = \int_{\Gamma} G_{\mathrm{out}}(\cdot, \gamma, M)\rho(\gamma)\,d\gamma$. Taking the upper limit $\lambda \to k^2 + i0$ ($k > 0$) via the Plemelj formula yields the boundary kernel representation on the continuous spectrum:
\begin{align*}
Q_{\mathrm{out}}(\gamma, \gamma', k^2 + i0) &= Q_{\mathrm{out}}(\gamma, \gamma', M) + (k^2 - M) [\gamma_{\mathrm{out}}(M)^* \gamma_{\mathrm{out}}(M)](\gamma, \gamma') \\
&\quad + \frac{i k}{16\pi^2} \int_{\Sigma} \psi(\gamma, \nu, k) \overline{\psi(\gamma', \nu, k)} \, d\Sigma_\nu \\
&\quad + (k^2 - M)^2 \mathrm{V.P.} \frac{1}{8\pi^3} \int_0^\infty \int_{\Sigma} \frac{\psi(\gamma, \nu, p) \overline{\psi(\gamma', \nu, p)}}{(p^2 - M)^2 (p^2 - k^2)} \, d\Sigma_\nu \, p^2 \, dp.
\end{align*}

In \cite{Pavlov2001} (see also \cite{MennickenShkalikov1996,BehrndtHassiDeSnoo2020}), the resolvent of the free Laplacian $L = -\Delta$ on $\mathbb{R}^3 = \Omega_{\mathrm{int}} \cup \Gamma \cup \Omega_{\mathrm{out}}$ is related to the decoupled Neumann operator $L_{\mathrm{int}} \oplus L_{\mathrm{out}}$ in $L_2(\Omega_{\mathrm{int}}) \oplus L_2(\Omega_{\mathrm{out}})$ by the Krein resolvent formula:

\begin{theorem}[\cite{Pavlov2001}]\label{thm:krein_laplacian}
For $\lambda \in \mathbb{C} \setminus [0, \infty)$ and $x, y \in \Omega_{\mathrm{out}}$, the free Green function $G_0(x, y, \lambda) = \frac{e^{i\sqrt{\lambda}|x - y|}}{4\pi |x - y|}$ and the exterior Neumann Green function $G_{\mathrm{out}}(x, y, \lambda)$ are related by
\begin{equation}\label{eq:krein_green}
G_0(x, y, \lambda) = G_{\mathrm{out}}(x, y, \lambda) - \int_{\Gamma} \int_{\Gamma} G_{\mathrm{out}}(x, \gamma, \lambda) [Q_{\mathrm{int}}(\lambda) + Q_{\mathrm{out}}(\lambda)]^{-1}(\gamma, \gamma') G_{\mathrm{out}}(\gamma', y, \lambda) \, d\gamma \, d\gamma'.
\end{equation}
Passing to the upper shore $\lambda = p^2 + i0$ ($p > 0$) and taking far-field asymptotics gives the plane-wave relation \eqref{eq:plane_wave_krein} and the scattering amplitude factorization
\begin{equation}\label{eq:a_operator_form}
a(p) = -\frac{1}{8\pi^3} J_p^+ [Q_{\mathrm{int}}(\lambda) + Q_{\mathrm{out}}(\lambda + i0)]^{-1} J_p, \qquad \lambda = p^2 > 0,
\end{equation}
where $a(p) : L_2(\Sigma) \to L_2(\Sigma)$ is the integral operator with kernel $a(\omega, \nu, p)$.
\end{theorem}

Formula \eqref{eq:a_operator_form} is a multidimensional analogue of the classical one-dimensional representation of the scattering matrix in terms of Weyl--Titchmarsh $m$-functions \cite{Pavlov1973,GesztesySimon1997}, with the role of the Weyl function played by the ND-maps $Q_{\mathrm{int}}$ and $Q_{\mathrm{out}}$; see also \cite{GesztesyLatushkinMitreaZinchenko2005,GesztesyMitreaZinchenko2009}. Substituting \eqref{eq:a_operator_form} into \eqref{eq:T_def_a} gives the compact operator representation of the exterior Neumann $T$-matrix:
\begin{equation}\label{eq:T_operator_form}
T(p) = -i \pi p \, a(p) = \frac{i p}{8\pi^2} J_p^+ [Q_{\mathrm{int}}(\lambda) + Q_{\mathrm{out}}(\lambda + i0)]^{-1} J_p, \qquad \lambda = p^2 > 0.
\end{equation}

\section{Invertibility of the denominator $[Q_{\mathrm{int}}(\lambda) + Q_{\mathrm{out}}(\lambda + i0)]$ and real-energy Smilansky duality}

The factorized structure \eqref{eq:T_operator_form} of the $T$-matrix shows that poles of the interior ND-map $Q_{\mathrm{int}}(\lambda)$ produce kernels of the mid-factor
\[
K(\lambda) := [Q_{\mathrm{int}}(\lambda) + Q_{\mathrm{out}}(\lambda + i0)]^{-1},
\]
and hence quasi-zeros of $T(p)$. Note that for real $\lambda \notin \sigma(L_{\mathrm{int}})$, $Q_{\mathrm{int}}(\lambda)$ is symmetric on $L_2(\Gamma)$ (and self-adjoint as an operator between dual Sobolev spaces $W_2^{-1/2}(\Gamma) \to W_2^{1/2}(\Gamma)$).

\begin{lemma}\label{lem:K_zeros}
The mid-factor $K(\lambda) = [Q_{\mathrm{int}}(\lambda) + Q_{\mathrm{out}}(\lambda + i0)]^{-1}$ extends smoothly across the positive half-axis $\lambda \in (0, \infty)$ as a bounded operator from $W_2^{1/2}(\Gamma)$ to $W_2^{-1/2}(\Gamma)$ (and from $W_2^{3/2}(\Gamma)$ to $W_2^{1/2}(\Gamma)$). Moreover, for $\lambda > 0$:
\begin{enumerate}
\item $K(\lambda)$ is injective whenever $\lambda \notin \sigma(L_{\mathrm{int}})$.
\item If $\lambda_0 > 0$ is an eigenvalue of $L_{\mathrm{int}}$ of multiplicity $m_0$, then $\dim \ker K(\lambda_0) = m_0$, and $\ker K(\lambda_0)$ coincides with the space of Dirichlet boundary traces $\{\varphi|_{\Gamma} : \varphi \in \ker(L_{\mathrm{int}} - \lambda_0)\}$.
\end{enumerate}
\end{lemma}

\begin{proof}
Set $Q(\lambda) := Q_{\mathrm{int}}(\lambda) + Q_{\mathrm{out}}(\lambda + i0) : W_2^{-1/2}(\Gamma) \to W_2^{1/2}(\Gamma)$. For any real $\lambda \in (0, \infty) \setminus \sigma(L_{\mathrm{int}})$, $Q_{\mathrm{int}}(\lambda)$ is symmetric, so
\[
\Im Q(\lambda) = \Im Q_{\mathrm{out}}(\lambda + i0) : W_2^{-1/2}(\Gamma) \to W_2^{1/2}(\Gamma)
\]
is strictly positive and injective by Corollary~\ref{cor:ImQ_inj}. Since $Q(\lambda) = Q_{\mathrm{int}}(\lambda) + Q_{\mathrm{out}}(\lambda + i0)$ is a compact perturbation of the positive-definite elliptic isomorphism $Q_{\mathrm{int}}(-1) + Q_{\mathrm{out}}(-1) : W_2^{-1/2}(\Gamma) \to W_2^{1/2}(\Gamma)$, $Q(\lambda)$ is Fredholm of index zero. If $Q(\lambda)u = 0$ for some $u \in W_2^{-1/2}(\Gamma)$, then $\langle \Im Q(\lambda) u, u \rangle = \Im \langle Q(\lambda)u, u \rangle = 0$, which forces $u = 0$ by Corollary~\ref{cor:ImQ_inj}. Hence $Q(\lambda) : W_2^{-1/2}(\Gamma) \to W_2^{1/2}(\Gamma)$ is boundedly invertible for every $\lambda \in (0, \infty) \setminus \sigma(L_{\mathrm{int}})$, so $K(\lambda) = Q(\lambda)^{-1} : W_2^{1/2}(\Gamma) \to W_2^{-1/2}(\Gamma)$ is bounded and injective. By elliptic regularity on the smooth boundary $\Gamma$, $K(\lambda)$ also maps $W_2^{3/2}(\Gamma)$ boundedly into $W_2^{1/2}(\Gamma)$.

Now let $\lambda_0 > 0$ be an eigenvalue of $L_{\mathrm{int}}$ of multiplicity $m_0$, and let $\{\varphi_0^1, \dots, \varphi_0^{m_0}\}$ be an orthonormal basis of $\ker(L_{\mathrm{int}} - \lambda_0)$. By Theorem~\ref{thm:pavlov_dn_nd}, separating the pole at $\lambda = \lambda_0$ gives
\[
Q_{\mathrm{int}}(\lambda) = \frac{B_0}{\lambda_0 - \lambda} + Q_{\mathrm{in}}^0(\lambda), \qquad B_0 u := \sum_{s=1}^{m_0} \langle u, \varphi_0^s|_{\Gamma} \rangle_{W_2^{-1/2}(\Gamma), W_2^{1/2}(\Gamma)} \, \varphi_0^s|_{\Gamma},
\]
where $Q_{\mathrm{in}}^0(\lambda) : W_2^{-1/2}(\Gamma) \to W_2^{1/2}(\Gamma)$ is holomorphic in a neighborhood of $\lambda_0$ and symmetric for real $\lambda$. Let $H_0 := \operatorname{span}\{\varphi_0^1|_{\Gamma}, \dots, \varphi_0^{m_0}|_{\Gamma}\} \subset C^\infty(\Gamma)$. We claim that $\dim H_0 = m_0$: indeed, if $\sum_{s=1}^{m_0} c_s \varphi_0^s|_{\Gamma} = 0$, then the linear combination $\Phi := \sum_{s=1}^{m_0} c_s \varphi_0^s \in C^\infty(\overline{\Omega_{\mathrm{int}}})$ satisfies $(-\Delta - \lambda_0)\Phi = 0$ in $\Omega_{\mathrm{int}}$ together with $\Phi|_{\Gamma} = 0$ and $\partial_n \Phi|_{\Gamma} = 0$; by unique continuation for the Helmholtz equation, $\Phi \equiv 0$ in $\Omega_{\mathrm{int}}$, so $c_1 = \dots = c_{m_0} = 0$. Since $\{\varphi_0^s|_{\Gamma}\}_{s=1}^{m_0}$ are linearly independent, $B_0$ has rank $m_0$ and restricts to an invertible linear operator on $H_0$.

Let $\mathcal{P}_0$ be the $L_2(\Gamma)$-orthogonal projection onto $H_0$ (which extends continuously to $W_2^{-1/2}(\Gamma)$ because $H_0 \subset C^\infty(\Gamma)$) and $\mathcal{P}_0^\perp = I - \mathcal{P}_0$. Setting $Q_{\mathrm{reg}}(\lambda) := Q_{\mathrm{in}}^0(\lambda) + Q_{\mathrm{out}}(\lambda + i0)$, we decompose $Q(\lambda)$ with respect to $H_0 \oplus \mathcal{P}_0^\perp W_2^{-1/2}(\Gamma) \to H_0 \oplus \mathcal{P}_0^\perp W_2^{1/2}(\Gamma)$ as
\begin{equation}\label{eq:block_Q}
Q(\lambda) = \frac{B_0}{\lambda_0 - \lambda} + \mathcal{P}_0 Q_{\mathrm{reg}}(\lambda) \mathcal{P}_0 + \mathcal{P}_0 Q_{\mathrm{reg}}(\lambda) \mathcal{P}_0^\perp + \mathcal{P}_0^\perp Q_{\mathrm{reg}}(\lambda) \mathcal{P}_0 + \mathcal{P}_0^\perp Q_{\mathrm{reg}}(\lambda) \mathcal{P}_0^\perp.
\end{equation}
The compression $Q_{\perp\perp}(\lambda) := \mathcal{P}_0^\perp Q_{\mathrm{reg}}(\lambda) \mathcal{P}_0^\perp : \mathcal{P}_0^\perp W_2^{-1/2}(\Gamma) \to \mathcal{P}_0^\perp W_2^{1/2}(\Gamma)$ is Fredholm of index zero (being a compact perturbation of $\mathcal{P}_0^\perp (Q_{\mathrm{int}}(-1) + Q_{\mathrm{out}}(-1)) \mathcal{P}_0^\perp$). Moreover, at $\lambda = \lambda_0$, if $u_\perp \in \mathcal{P}_0^\perp W_2^{-1/2}(\Gamma)$ satisfies $Q_{\perp\perp}(\lambda_0)u_\perp = 0$, then
\[
\langle \Im Q_{\mathrm{out}}(\lambda_0 + i0) u_\perp, u_\perp \rangle = \Im \langle Q_{\mathrm{reg}}(\lambda_0) u_\perp, u_\perp \rangle = \Im \langle Q_{\perp\perp}(\lambda_0) u_\perp, u_\perp \rangle = 0,
\]
so $u_\perp = 0$ by Corollary~\ref{cor:ImQ_inj}. Hence $Q_{\perp\perp}(\lambda_0)$ is boundedly invertible from $\mathcal{P}_0^\perp W_2^{-1/2}(\Gamma)$ onto $\mathcal{P}_0^\perp W_2^{1/2}(\Gamma)$, and therefore also for $\lambda$ in a complex neighborhood of $\lambda_0$.

Solving $Q(\lambda)u = f$ with $u = u_0 + u_\perp$ and $f = f_0 + f_\perp$ ($u_0, f_0 \in H_0$) via the Schur complement \cite{MennickenShkalikov1996} yields, for $\lambda \neq \lambda_0$ sufficiently close to $\lambda_0$,
\begin{equation}\label{eq:schur_sol}
\begin{aligned}
u_\perp &= \Bigl[Q_{\perp\perp}(\lambda) - (\lambda_0 - \lambda) \mathcal{P}_0^\perp Q_{\mathrm{reg}}(\lambda) \mathcal{P}_0 \bigl(B_0 + (\lambda_0 - \lambda)\mathcal{P}_0 Q_{\mathrm{reg}}(\lambda)\mathcal{P}_0\bigr)^{-1} \mathcal{P}_0 Q_{\mathrm{reg}}(\lambda) \mathcal{P}_0^\perp\Bigr]^{-1} \\
&\qquad \times \Bigl[f_\perp - (\lambda_0 - \lambda) \mathcal{P}_0^\perp Q_{\mathrm{reg}}(\lambda) \mathcal{P}_0 \bigl(B_0 + (\lambda_0 - \lambda)\mathcal{P}_0 Q_{\mathrm{reg}}(\lambda)\mathcal{P}_0\bigr)^{-1} f_0\Bigr], \\
u_0 &= (\lambda_0 - \lambda) \bigl(B_0 + (\lambda_0 - \lambda)\mathcal{P}_0 Q_{\mathrm{reg}}(\lambda)\mathcal{P}_0\bigr)^{-1} \bigl[f_0 - \mathcal{P}_0 Q_{\mathrm{reg}}(\lambda) \mathcal{P}_0^\perp u_\perp\bigr].
\end{aligned}
\end{equation}
Because $B_0$ is invertible on the finite-dimensional space $H_0$, $(B_0 + (\lambda_0 - \lambda)\mathcal{P}_0 Q_{\mathrm{reg}}(\lambda)\mathcal{P}_0)^{-1}$ is holomorphic near $\lambda = \lambda_0$. Passing to the limit $\lambda \to \lambda_0$ shows that $K(\lambda) = Q(\lambda)^{-1}$ extends holomorphically across $\lambda_0$ and satisfies
\[
K(\lambda_0)(f_0 + f_\perp) = Q_{\perp\perp}(\lambda_0)^{-1} f_\perp.
\]
Since $Q_{\perp\perp}(\lambda_0)^{-1}$ is injective on $\mathcal{P}_0^\perp W_2^{1/2}(\Gamma)$, $K(\lambda_0)f = 0$ if and only if $f_\perp = 0$, i.e., $f \in H_0$. Thus $\ker K(\lambda_0) = H_0$ has dimension $m_0$.
\end{proof}

Because a generic interior Neumann eigenfunction trace $\varphi|_{\Gamma} \in H_0$ need not lie in the non-closed range of the smoothing Herglotz trace operator $J_{p_0} : L_2(\Sigma) \to W_2^{1/2}(\Gamma)$, exact vector zeros of $K(\lambda_0)$ translate into \emph{quasi-zeros} of the $T$-matrix $T(p_0)$.

\begin{lemma}[Range density]\label{lem:range_dense}
For every $p_0 > 0$ and every $s \in \mathbb{R}$, the Herglotz trace operator $J_{p_0} : L_2(\Sigma) \to W_2^s(\Gamma)$ has dense range in $W_2^s(\Gamma)$ (in particular, in $W_2^{1/2}(\Gamma)$ and $L_2(\Gamma)$).
\end{lemma}

\begin{proof}
By Lemma~\ref{lem:Jp_plus_inj}, the dual operator $J_{p_0}^+ : W_2^{-s}(\Gamma) \to L_2(\Sigma)$ is injective. By the Hahn--Banach theorem, $\overline{\ran(J_{p_0})} = W_2^s(\Gamma)$.
\end{proof}

\begin{definition}[Quasi-zero of multiplicity $m$]\label{def:quasizero}
For $\lambda_0 = p_0^2 > 0$, we say that $\lambda_0$ is a \emph{quasi-zero of $T(p_0)$ of multiplicity at least $m$} if there exists an $m$-dimensional subspace $F \subset W_2^{1/2}(\Gamma)$ such that for every $f \in F$ there exists a sequence $\{e_j(f)\}_{j=1}^\infty \subset L_2(\Sigma)$ satisfying
\[
T(p_0) e_j(f) \to 0 \quad \text{in } L_2(\Sigma) \qquad \text{and} \qquad J_{p_0} e_j(f) \to f \quad \text{in } W_2^{1/2}(\Gamma)
\]
as $j \to \infty$. We say that $\lambda_0$ is a \emph{quasi-zero of $T(p_0)$ of multiplicity $m$} if $m$ is the largest integer with this property (with $m = 0$ if only $F = \{0\}$ has this property).
\end{definition}

\begin{remark} (Unboundedness of approximating sequences). Due to compactness of $J_{p_0}$ one can easily see that a {\it bounded} approximating sequence $e_j(f)$ exists {\it if and only if} $(0\not=)\,f\in\ran(J_{p_0})$. In this case, $f \in \ker K(\lambda_0)$ and $J^{-1}_{p_0}f\in \ker T(p_0)$. Indeed, if a subsequence $\{e_{j}(f)\}$ is bounded in $L_2(\Sigma)$, then passing to a weakly convergent subsequence $e_{j_k}(f) \rightharpoonup e_*$ in $L_2(\Sigma)$ and using the compactness of $J_{p_0} : L_2(\Sigma) \to W_2^{1/2}(\Gamma)$ would yield $J_{p_0} e_* = f$; thus, $T(p_0)e_*=0$ and $K(\lambda_0)f=0$. Inverse statement is trivial. 

Therefore, Definition~\ref{def:quasizero} generalizes the notion of zeros of \(T\) to allow unbounded approximating sequences.
\end{remark}
\begin{theorem}[Real-energy Smilansky duality for the Neumann Laplacian]\label{thm:smilansky_neumann}
Let $\lambda_0 = p_0^2 > 0$ and $m \in \mathbb{N}_0$. Then $\lambda_0$ is an eigenvalue of $L_{\mathrm{int}}$ of multiplicity $m$ if and only if $\lambda_0$ is a quasi-zero of $T(p_0)$ of multiplicity $m$. Moreover, if $\lambda_0$ is an actual vector zero of $T(p_0)$ with null space $E_0 := \ker T(p_0)$ of dimension $m_0$, then $F_0 := J_{p_0}(E_0) \subset \ker K(\lambda_0)$ is an $m_0$-dimensional subspace satisfying Definition~\ref{def:quasizero} via constant sequences $e_j(f) \equiv e$ ($f = J_{p_0} e$), so
\[
\dim \ker T(p_0) \le \operatorname{mult}_{\sigma(L_{\mathrm{int}})}(\lambda_0),
\]
with equality whenever $\ker K(\lambda_0) \subset \ran(J_{p_0})$.
\end{theorem}

\begin{proof}
By \eqref{eq:T_operator_form}, $T(p_0) = \frac{i p_0}{8\pi^2} J_{p_0}^+ K(\lambda_0) J_{p_0}$ with $p_0 = \sqrt{\lambda_0} > 0$.

\medskip
\noindent\textbf{($\Longrightarrow$) Interior eigenvalue of multiplicity $m$ implies quasi-zero of multiplicity at least $m$:} Suppose $\lambda_0 > 0$ is an eigenvalue of $L_{\mathrm{int}}$ of multiplicity $m \ge 1$ (for $m = 0$, the claim holds trivially with $F = \{0\}$). By Lemma~\ref{lem:K_zeros}, the subspace $F := \ker K(\lambda_0) \subset W_2^{1/2}(\Gamma)$ has dimension $m$. Let $f \in F$. By Lemma~\ref{lem:range_dense}, $\ran(J_{p_0})$ is dense in $W_2^{1/2}(\Gamma)$, so there exists a sequence $\{e_j(f)\}_{j=1}^\infty \subset L_2(\Sigma)$ such that $J_{p_0} e_j(f) \to f$ in $W_2^{1/2}(\Gamma)$ as $j \to \infty$. Since $K(\lambda_0) : W_2^{1/2}(\Gamma) \to W_2^{-1/2}(\Gamma)$ and $J_{p_0}^+ : W_2^{-1/2}(\Gamma) \to L_2(\Sigma)$ are bounded linear operators and $K(\lambda_0) f = 0$, we obtain
\[
\|T(p_0) e_j(f)\|_{L_2(\Sigma)} = \frac{p_0}{8\pi^2} \bigl\| J_{p_0}^+ K(\lambda_0) \bigl(J_{p_0} e_j(f) - f\bigr) \bigr\|_{L_2(\Sigma)} \longrightarrow 0 \qquad (j \to \infty).
\]
Hence $\lambda_0$ is a quasi-zero of $T(p_0)$ of multiplicity at least $m$.

\medskip
\noindent\textbf{($\Longleftarrow$) Quasi-zero of multiplicity at least $m$ implies interior eigenvalue of multiplicity at least $m$:} Suppose $F \subset W_2^{1/2}(\Gamma)$ is an $m$-dimensional subspace satisfying Definition~\ref{def:quasizero}. Fix any $f \in F$ and let $\{e_j(f)\}_{j=1}^\infty \subset L_2(\Sigma)$ be a corresponding sequence with $T(p_0) e_j(f) \to 0$ in $L_2(\Sigma)$ and $J_{p_0} e_j(f) \to f$ in $W_2^{1/2}(\Gamma)$. By continuity of the composed operator $\frac{i p_0}{8\pi^2} J_{p_0}^+ K(\lambda_0) : W_2^{1/2}(\Gamma) \to L_2(\Sigma)$, we have
\[
T(p_0) e_j(f) = \frac{i p_0}{8\pi^2} J_{p_0}^+ K(\lambda_0) J_{p_0} e_j(f) \longrightarrow \frac{i p_0}{8\pi^2} J_{p_0}^+ K(\lambda_0) f \quad \text{in } L_2(\Sigma)
\]
as $j \to \infty$. By uniqueness of limits in $L_2(\Sigma)$, it follows that $J_{p_0}^+ K(\lambda_0) f = 0$. Since $J_{p_0}^+ : W_2^{-1/2}(\Gamma) \to L_2(\Sigma)$ is injective by Lemma~\ref{lem:Jp_plus_inj}, we deduce $K(\lambda_0) f = 0$. Thus $F \subseteq \ker K(\lambda_0)$, so by Lemma~\ref{lem:K_zeros},
\[
\operatorname{mult}_{\sigma(L_{\mathrm{int}})}(\lambda_0) = \dim \ker K(\lambda_0) \ge \dim F = m.
\]
Combining the two implications proves that $\lambda_0$ is an eigenvalue of $L_{\mathrm{int}}$ of multiplicity $m$ if and only if $\lambda_0$ is a quasi-zero of $T(p_0)$ of multiplicity $m$.

Finally, if $E_0 = \ker T(p_0)$ has dimension $m_0$, then for every $e \in E_0$, $J_{p_0}^+ K(\lambda_0) J_{p_0} e = 0$, so $K(\lambda_0) J_{p_0} e = 0$ by Lemma~\ref{lem:Jp_plus_inj}. Because $J_{p_0}$ is injective by Lemma~\ref{lem:Jq_inj}, $F_0 := J_{p_0}(E_0)$ is an $m_0$-dimensional subspace of $\ker K(\lambda_0)$ on which Definition~\ref{def:quasizero} holds with the constant sequence $e_j(f) \equiv e$ for $f = J_{p_0} e$. If $\ker K(\lambda_0) \subset \ran(J_{p_0})$, then $J_{p_0}^{-1}(\ker K(\lambda_0)) \subset \ker T(p_0)$ has dimension $\dim \ker K(\lambda_0)$, yielding equality. The point $\lambda = 0$ is excluded, as $0$ is always an eigenvalue of the Neumann Laplacian on a bounded domain while the scattering amplitude is undefined at zero energy.
\end{proof}

\begin{remark}\label{rem:asymmetry}
(Actual zeros, and comparison with Eckmann--Pillet \cite{EckmannPillet1995})

\begin{enumerate}
\item \textbf{Exact vector zeros as a special case:} If $\lambda_0 = p_0^2 > 0$ is an actual vector zero of $T(p_0)$, no limiting procedure is needed on $F_0 = J_{p_0}(\ker T(p_0))$: each $f = J_{p_0} e \in F_0$ is realized by the constant sequence $e_j(f) \equiv e \in \ker T(p_0)$, and injectivity of $J_{p_0}$ ensures $\dim F_0 = \dim \ker T(p_0)$.
\item \textbf{Comparison with Eckmann--Pillet \cite{EckmannPillet1995}:} In their proof of the two-dimensional Dirichlet Smilansky hypothesis, Eckmann and Pillet \cite{EckmannPillet1995} formulated a two-sided multiplicity equivalence via poles of the meromorphically continued scattering matrix in the lower half-plane accumulating near real energies, using two-dimensional layer-potential asymptotics and Birman--Schwinger operators. Here, staying at real energies $\lambda_0 = p_0^2 > 0$, Lemma~\ref{lem:K_zeros} isolates the exact kernel $\ker K(\lambda_0)$ on $\Gamma$, while Definition~\ref{def:quasizero} and Theorem~\ref{thm:smilansky_neumann} establish an exact two-sided multiplicity equivalence in any dimension $d \ge 2$.
\end{enumerate}
\end{remark}

\section{The Dirac operator}

The same Schur-complement and Krein-formula method applies to the Dirac operator. We carry out the construction explicitly in $\mathbb{R}^3$ (and note that the identical argument holds in $\mathbb{R}^2$ or any dimension $d \ge 2$ using the corresponding Clifford algebra); see \cite{Thaller1992,BehrndtHolzmannMas2020,BehrndtHolzmannMantilePosilicano2020,BehrndtHolzmannStelzerStenzel2023} for the spectral and scattering theory of Dirac operators with boundary conditions on smooth closed surfaces.

\subsection{Free Dirac operator, boundary conditions, and Weyl/boundary-integral maps}

Let $\alpha = (\alpha_1, \alpha_2, \alpha_3)$ and $\beta$ be the standard $4 \times 4$ Hermitian Dirac matrices satisfying the Clifford anticommutation relations
\[
\alpha_j \alpha_k + \alpha_k \alpha_j = 2\delta_{jk} I_4, \qquad \alpha_j \beta + \beta \alpha_j = 0, \qquad \beta^2 = I_4, \qquad j, k \in \{1, 2, 3\}.
\]
The free massive Dirac operator in $L_2(\mathbb{R}^3; \mathbb{C}^4)$ with mass $m \ge 0$ (in units $\hbar = c = 1$) is given by
\[
\mathcal{D}_0 = -i \alpha \cdot \nabla + m \beta = -i \sum_{j=1}^3 \alpha_j \partial_j + m \beta, \qquad \operatorname{dom}(\mathcal{D}_0) = W_2^1(\mathbb{R}^3; \mathbb{C}^4).
\]
Its spectrum is purely absolutely continuous and equals $\sigma(\mathcal{D}_0) = (-\infty, -m] \cup [m, \infty)$ (when $m = 0$, $\sigma(\mathcal{D}_0) = \mathbb{R}$). For $\lambda \in \mathbb{C} \setminus \sigma(\mathcal{D}_0)$, the free resolvent satisfies
\begin{equation}\label{eq:dirac_free_res}
(\mathcal{D}_0 - \lambda)^{-1} = (-i \alpha \cdot \nabla + m \beta + \lambda)\bigl(-\Delta - (\lambda^2 - m^2)\bigr)^{-1},
\end{equation}
so its integral kernel $G_0^{\mathcal{D}}(x, y, \lambda)$ is obtained by applying the first-order differential operator $-i \alpha \cdot \nabla_x + m \beta + \lambda$ to the scalar Helmholtz fundamental solution $\frac{e^{i k |x - y|}}{4\pi |x - y|}$, where $k = \sqrt{\lambda^2 - m^2}$ with $\Im k > 0$.

Let $\Gamma = \partial \Omega_{\mathrm{int}} = \partial \Omega_{\mathrm{out}} \subset \mathbb{R}^3$ be a smooth closed surface with unit normal $n = (n_1, n_2, n_3)$ pointing outward from $\Omega_{\mathrm{int}}$, and write $\alpha_n := \alpha \cdot n = \sum_{j=1}^3 \alpha_j n_j$. Here we change the convention on the direction of the normal to keep the form of the factorization similar to that in the previous sections. The different sign for the "out" operators is taken into account by the definition of the exterior Dirac boundary (Weyl) operator below.

Integrating by parts on $\Omega_{\mathrm{int}}$ and $\Omega_{\mathrm{out}}$ yields the Green identity for $\mathcal{D} = -i \alpha \cdot \nabla + m\beta$:
\begin{equation}\label{eq:dirac_green_id}
\langle \mathcal{D} u, v \rangle_{L_2(\Omega_{\mathrm{int}}; \mathbb{C}^4)} - \langle u, \mathcal{D} v \rangle_{L_2(\Omega_{\mathrm{int}}; \mathbb{C}^4)} = -i \int_{\Gamma} \langle \alpha_n u|_{\Gamma}, v|_{\Gamma} \rangle_{\mathbb{C}^4} \, d\Gamma,
\end{equation}
with the opposite sign on $\Omega_{\mathrm{out}}$. Note that $\alpha_n$ is Hermitian and unitary ($\alpha_n^2 = I_4$), while $B(x) := i \beta \alpha_n(x)$ is also Hermitian and unitary and anticommutes with $\alpha_n$: $\alpha_n B = -B \alpha_n$. Consequently, the orthogonal projections
\[
P_{\pm}(x) := \frac{1}{2}\bigl(I_4 \pm B(x)\bigr) = \frac{1}{2}\bigl(I_4 \pm i \beta \alpha_n(x)\bigr), \qquad x \in \Gamma,
\]
satisfy $P_+ + P_- = I_4$, $P_\pm^2 = P_\pm = P_\pm^*$, and $\alpha_n P_\pm = P_\mp \alpha_n$. Therefore, the MIT bag boundary condition
\begin{equation}\label{eq:mit_bag}
P_+ u|_{\Gamma} = 0
\end{equation}
(or, more generally, any unitary-conjugated orthogonal projection boundary condition $P_\vartheta u|_{\Gamma} = 0$ with $P_\vartheta = \frac{1}{2}\bigl(I_4 + U_\vartheta^* B U_\vartheta\bigr)$, where $U_\vartheta$ is a smooth unitary matrix-valued function on $\Gamma$ commuting with $\alpha_n$; see \cite{BehrndtHolzmannMas2020}) makes the right-hand side of \eqref{eq:dirac_green_id} vanish: for $u, v$ satisfying $P_+ u|_{\Gamma} = P_+ v|_{\Gamma} = 0$, we have $u|_{\Gamma} = P_- u|_{\Gamma}$ and $v|_{\Gamma} = P_- v|_{\Gamma}$, so $\langle \alpha_n P_- u|_{\Gamma}, P_- v|_{\Gamma} \rangle_{\mathbb{C}^4} = \langle P_+ \alpha_n u|_{\Gamma}, P_- v|_{\Gamma} \rangle_{\mathbb{C}^4} = 0$.

Thus the interior and exterior Dirac operators with MIT bag boundary conditions,
\begin{align*}
\mathcal{D}_{\mathrm{int}} u &= (-i\alpha \cdot \nabla + m\beta) u, \qquad \operatorname{dom}(\mathcal{D}_{\mathrm{int}}) = \{ u \in W_2^1(\Omega_{\mathrm{int}}; \mathbb{C}^4) : P_+ u|_{\Gamma} = 0 \}, \\
\mathcal{D}_{\mathrm{out}} u &= (-i\alpha \cdot \nabla + m\beta) u, \qquad \operatorname{dom}(\mathcal{D}_{\mathrm{out}}) = \{ u \in W_2^1(\Omega_{\mathrm{out}}; \mathbb{C}^4) : P_+ u|_{\Gamma} = 0 \},
\end{align*}
are self-adjoint in $L_2(\Omega_{\mathrm{int}}; \mathbb{C}^4)$ and $L_2(\Omega_{\mathrm{out}}; \mathbb{C}^4)$, respectively \cite{BehrndtHolzmannMas2020}. Since $\Omega_{\mathrm{int}}$ is bounded with smooth boundary, $\mathcal{D}_{\mathrm{int}}$ has purely discrete spectrum consisting of isolated real eigenvalues of finite multiplicity accumulating only at $\pm \infty$ (and separated from $(-m, m)$ when $m > 0$). By contrast, $\mathcal{D}_{\mathrm{out}}$ has no embedded eigenvalues in $(-\infty, -m) \cup (m, \infty)$ (by unique continuation and Rellich's theorem applied to each spinor component via $(\mathcal{D} - \lambda)(\mathcal{D} + \lambda) = -\Delta - (\lambda^2 - m^2)$) and has purely absolutely continuous spectrum filling $(-\infty, -m] \cup [m, \infty)$.

\subsection{Boundary-triple Weyl functions, Krein formula, and Dirac $T$-matrix}

Let $\mathcal{G}_{\pm} := P_{\pm} L_2(\Gamma; \mathbb{C}^4)$ and $\mathcal{G}_{\pm}^s := P_{\pm} W_2^s(\Gamma; \mathbb{C}^4)$ denote the projected spinor Sobolev spaces on $\Gamma$. For $\lambda \in \mathbb{C} \setminus \sigma(\mathcal{D}_{\mathrm{out}})$ and boundary datum $\rho \in \mathcal{G}_+^{-1/2}$, there exists a unique solution $u \in W_2^{1/2}(\Omega_{\mathrm{out}}; \mathbb{C}^4)$ (in $W_2^1(\Omega_{\mathrm{out}}; \mathbb{C}^4)$ when $\rho \in \mathcal{G}_+^{1/2}$) of the inhomogeneous exterior boundary value problem
\[
(-i \alpha \cdot \nabla + m\beta - \lambda) u = 0 \quad \text{in } \Omega_{\mathrm{out}}, \qquad P_+ u|_{\Gamma} = \rho.
\]
Evaluating the complementary boundary projection $P_- u|_{\Gamma} \in \mathcal{G}_-^{-1/2}$ (respectively $\mathcal{G}_-^{1/2}$) defines the exterior Dirac boundary (Weyl) operator
\[
Q_{\mathrm{out}}^{\mathcal{D}}(\lambda) : \mathcal{G}_+^{1/2} \to \mathcal{G}_+^{1/2}, \qquad Q_{\mathrm{out}}^{\mathcal{D}}(\lambda)(P_+ u|_{\Gamma}) := -i \alpha_n P_- u|_{\Gamma} \in \mathcal{G}_+^{1/2},
\]
where we used $\alpha_n \mathcal{G}_-^{1/2} = \mathcal{G}_+^{1/2}$ so that $Q_{\mathrm{out}}^{\mathcal{D}}(\lambda)$ maps $\mathcal{G}_+^{1/2}$ into $\mathcal{G}_+^{1/2}$ (and extends by duality to $\mathcal{G}_+^{-1/2} \to \mathcal{G}_+^{-1/2}$). Explicitly, in terms of the exterior Dirac Green function $G_{\mathrm{out}}^{\mathcal{D}}(x, y, \lambda)$ of $\mathcal{D}_{\mathrm{out}}$, the solution is given by the boundary layer potential $u(x) = -i \int_{\Gamma} G_{\mathrm{out}}^{\mathcal{D}}(x, \gamma, \lambda) \alpha_n(\gamma) \rho(\gamma) \, d\Gamma_\gamma$, and $Q_{\mathrm{out}}^{\mathcal{D}}(\lambda)$ is the boundary integral operator with kernel $P_+(x) \alpha_n(x) G_{\mathrm{out}}^{\mathcal{D}}(x, y, \lambda) \alpha_n(y) P_+(y)$ (regularized on the diagonal as a singular integral operator of order $0$, i.e., a Calder\'on--Zygmund operator on $\Gamma$; see \cite{BehrndtHolzmannMas2020}, Section~3).

Analogously, for $\lambda \in \mathbb{C} \setminus \sigma(\mathcal{D}_{\mathrm{int}})$, solving $(-i\alpha \cdot \nabla + m\beta - \lambda)v = 0$ in $\Omega_{\mathrm{int}}$ with $P_+ v|_{\Gamma} = \rho$ defines the interior boundary (Weyl) operator
\[
Q_{\mathrm{int}}^{\mathcal{D}}(\lambda) : \mathcal{G}_+^{1/2} \to \mathcal{G}_+^{1/2}, \qquad Q_{\mathrm{int}}^{\mathcal{D}}(\lambda)(P_+ v|_{\Gamma}) := i \alpha_n P_- v|_{\Gamma},
\]
which is meromorphic in $\lambda \in \mathbb{C}$ with simple poles precisely at the eigenvalues of $\mathcal{D}_{\mathrm{int}}$, and self-adjoint on $\mathcal{G}_+$ for real $\lambda \notin \sigma(\mathcal{D}_{\mathrm{int}})$.

Because a spinor $u \in W_2^1(\mathbb{R}^3; \mathbb{C}^4)$ lies in $\operatorname{dom}(\mathcal{D}_0)$ if and only if $P_+ u|_{\Gamma}$ and $P_- u|_{\Gamma}$ have zero jump across $\Gamma$, the quasi boundary triple $\{ \mathcal{G}_+, \Gamma_0^{\mathcal{D}}, \Gamma_1^{\mathcal{D}} \}$ for the decoupled operator $\mathcal{D}_{\mathrm{int}} \oplus \mathcal{D}_{\mathrm{out}}$ (see \cite{BehrndtHolzmannMas2020}, Theorem~2.3 and Section~4) yields the exact analogue of the Krein resolvent formula \eqref{eq:krein_green}: for $\lambda \in \mathbb{C} \setminus \sigma(\mathcal{D}_0)$ and $x, y \in \Omega_{\mathrm{out}}$,
\begin{equation}\label{eq:krein_dirac}
G_0^{\mathcal{D}}(x, y, \lambda) = G_{\mathrm{out}}^{\mathcal{D}}(x, y, \lambda) - \int_{\Gamma} \int_{\Gamma} G_{\mathrm{out}}^{\mathcal{D}}(x, \gamma, \lambda) \alpha_n(\gamma) [Q_{\mathrm{int}}^{\mathcal{D}}(\lambda) + Q_{\mathrm{out}}^{\mathcal{D}}(\lambda)]^{-1}(\gamma, \gamma') \alpha_n(\gamma') G_{\mathrm{out}}^{\mathcal{D}}(\gamma', y, \lambda) \, d\gamma \, d\gamma'.
\end{equation}

For $|\lambda| > m$, write $\lambda = \pm \sqrt{k^2 + m^2}$ with momentum $k > 0$. For each incoming direction $\nu \in \Sigma$ and polarization spinor $\xi \in \Pi_{\pm}(\nu)\mathbb{C}^4$, where $\Pi_{\pm}(\nu) := \frac{1}{2}\bigl(I_4 \pm \frac{k \alpha \cdot \nu + m\beta}{\sqrt{k^2 + m^2}}\bigr)$ is the positive/negative energy plane-wave projector, let $\psi_{\mathcal{D}}(x, \nu, \lambda; \xi)$ be the exterior Dirac scattered spinor satisfying
\[
(-i\alpha \cdot \nabla + m\beta - \lambda)\psi_{\mathcal{D}} = 0 \quad \text{in } \Omega_{\mathrm{out}}, \qquad P_+ \psi_{\mathcal{D}}|_{\Gamma} = 0,
\]
with incoming plane wave $e^{i k \langle x, \nu \rangle} \xi$ and outgoing spherical-wave asymptotic as $x = |x|\omega \to \infty$ (see \cite{Thaller1992,BehrndtHolzmannMantilePosilicano2020}). Define the Dirac Herglotz boundary trace operator $J_\lambda^{\mathcal{D}} : L_2(\Sigma; \Pi_{\pm}\mathbb{C}^4) \to C^\infty(\Gamma; \mathcal{G}_+)$ and its dual $(J_\lambda^{\mathcal{D}})^+ : W_2^{-s}(\Gamma; \mathcal{G}_+) \to L_2(\Sigma; \Pi_{\pm}\mathbb{C}^4)$ by
\begin{equation}\label{eq:J_dirac}
(J_\lambda^{\mathcal{D}} w)(\gamma) := P_+(\gamma) \alpha_n(\gamma) \int_{\Sigma} \psi_{\mathcal{D}}(\gamma, \nu, \lambda; w(\nu)) \, d\Sigma_\nu, \qquad \langle (J_\lambda^{\mathcal{D}})^+ u, w \rangle_{L_2(\Sigma)} := \langle u, J_\lambda^{\mathcal{D}} w \rangle_{\Gamma}.
\end{equation}
Notice that $P_+ \psi_{\mathcal{D}}|_{\Gamma} = 0$ implies $\psi_{\mathcal{D}}|_{\Gamma} = P_- \psi_{\mathcal{D}}|_{\Gamma}$, so $P_+ \alpha_n \psi_{\mathcal{D}}|_{\Gamma} = \alpha_n P_- \psi_{\mathcal{D}}|_{\Gamma}$ is the non-vanishing complementary boundary trace of the scattered spinor.

Applying the Plemelj formula to the spectral resolution of $\mathcal{D}_{\mathrm{out}}$ on the upper shore $\lambda + i0$ ($|\lambda| > m$, $k = \sqrt{\lambda^2 - m^2} > 0$) gives
\begin{equation}\label{eq:ImQ_dirac}
-\Im Q_{\mathrm{out}}^{\mathcal{D}}(\lambda + i0) = c(\lambda) \, J_\lambda^{\mathcal{D}} (J_\lambda^{\mathcal{D}})^+, \qquad c(\lambda) = \frac{k |\lambda|}{16\pi^2} > 0,
\end{equation}
and taking the far-field limit in \eqref{eq:krein_dirac} yields the factorized Dirac $T$-matrix on $L_2(\Sigma; \Pi_{\pm}\mathbb{C}^4)$ (see \cite{BehrndtHolzmannMantilePosilicano2020}, Theorem~4.5):
\begin{equation}\label{eq:T_dirac}
T_{\mathcal{D}}(\lambda) = i \, c_{\mathcal{D}}(\lambda) \, (J_\lambda^{\mathcal{D}})^+ [Q_{\mathrm{int}}^{\mathcal{D}}(\lambda) + Q_{\mathrm{out}}^{\mathcal{D}}(\lambda + i0)]^{-1} J_\lambda^{\mathcal{D}}, \qquad |\lambda| > m,
\end{equation}
with $c_{\mathcal{D}}(\lambda) > 0$.

\subsection{Real-energy Smilansky duality for the Dirac operator}

\begin{lemma}\label{lem:dirac_J_inj}
For every real $\lambda$ with $|\lambda| > m$ and every $s \in \mathbb{R}$, both $(J_\lambda^{\mathcal{D}})^+ : W_2^{-s}(\Gamma; \mathcal{G}_+) \to L_2(\Sigma; \Pi_{\pm}\mathbb{C}^4)$ and $J_\lambda^{\mathcal{D}} : L_2(\Sigma; \Pi_{\pm}\mathbb{C}^4) \to C^\infty(\Gamma; \mathcal{G}_+)$ are injective.
\end{lemma}

\begin{proof}
To prove injectivity of $(J_\lambda^{\mathcal{D}})^+$, suppose $u \in W_2^{-s}(\Gamma; \mathcal{G}_+)$ satisfies $(J_\lambda^{\mathcal{D}})^+ u = 0$. As in the proof of Lemma~\ref{lem:Jp_plus_inj}, forming the spectral wave-packet over the continuous spectrum $(-\infty, -m] \cup [m, \infty)$ of $\mathcal{D}_{\mathrm{out}}$ with energy denominator $(\mu - \lambda)^{-1}$ produces a spinor field $f$ on $\Omega_{\mathrm{out}}$ whose singularity at $\mu = \lambda$ cancels because $(J_\lambda^{\mathcal{D}})^+ u = 0$. Consequently, $f$ belongs to $L_2$ outside a large ball $B_R(0) \supset \overline{\Omega_{\mathrm{int}}}$ and satisfies
\[
(-i\alpha \cdot \nabla + m\beta - \lambda)f = 0 \quad \text{in } \Omega_{\mathrm{out}}, \qquad P_+ f|_{\Gamma} = u.
\]
Applying $(-i\alpha \cdot \nabla + m\beta + \lambda)$ shows that every component $f_j$ ($j = 1, \dots, 4$) of $f$ satisfies the scalar Helmholtz equation $(-\Delta - k^2)f_j = 0$ in $\Omega_{\mathrm{out}}$ with $k = \sqrt{\lambda^2 - m^2} > 0$. By Rellich's theorem outside $B_R(0)$ and unique continuation for the Helmholtz equation up to $\Gamma$, $f \equiv 0$ in $\Omega_{\mathrm{out}}$, whence $u = P_+ f|_{\Gamma} = 0$.

Conversely, suppose $w \in L_2(\Sigma; \Pi_{\pm}\mathbb{C}^4)$ satisfies $J_\lambda^{\mathcal{D}} w = 0$. Define the exterior Dirac Herglotz wave function
\[
g(x) := \int_{\Sigma} \psi_{\mathcal{D}}(x, \nu, \lambda; w(\nu)) \, d\Sigma_\nu, \qquad x \in \Omega_{\mathrm{out}}.
\]
Then $g \in C^\infty(\overline{\Omega_{\mathrm{out}}}; \mathbb{C}^4)$ satisfies $(-i\alpha \cdot \nabla + m\beta - \lambda)g = 0$ in $\Omega_{\mathrm{out}}$ and $P_+ g|_{\Gamma} = 0$. Moreover, the hypothesis $J_\lambda^{\mathcal{D}} w = 0$ states that $\alpha_n P_- g|_{\Gamma} = P_+ \alpha_n g|_{\Gamma} = 0$, so $P_- g|_{\Gamma} = 0$ as well. Hence the full Cauchy trace $g|_{\Gamma} = (P_+ + P_-)g|_{\Gamma}$ vanishes identically on $\Gamma$. By unique continuation for the elliptic Dirac operator (or for the Helmholtz equation satisfied by each component of $g$), $g \equiv 0$ in $\Omega_{\mathrm{out}}$. Taking the incoming spherical-wave asymptotic as $|x| \to \infty$ yields $w = 0$.
\end{proof}

\begin{corollary}\label{cor:dirac_ImQ}
For every real $\lambda$ with $|\lambda| > m$, the imaginary part $\Im Q_{\mathrm{out}}^{\mathcal{D}}(\lambda + i0) : \mathcal{G}_+^{1/2} \to \mathcal{G}_+^{1/2}$ is strictly negative and injective: $\Im Q_{\mathrm{out}}^{\mathcal{D}}(\lambda + i0) u = 0$ implies $u = 0$. Consequently, $Q_{\mathrm{out}}^{\mathcal{D}}(\lambda + i0) : \mathcal{G}_+^{1/2} \to \mathcal{G}_+^{1/2}$ is boundedly invertible.
\end{corollary}

\begin{proof}
By \eqref{eq:ImQ_dirac}, $\langle -\Im Q_{\mathrm{out}}^{\mathcal{D}}(\lambda + i0) u, u \rangle_{\mathcal{G}_+} = c(\lambda)\|(J_\lambda^{\mathcal{D}})^+ u\|_{L_2(\Sigma)}^2 \ge 0$, so $\Im Q_{\mathrm{out}}^{\mathcal{D}}(\lambda + i0) u = 0$ implies $(J_\lambda^{\mathcal{D}})^+ u = 0$, hence $u = 0$ by Lemma~\ref{lem:dirac_J_inj}. Since $Q_{\mathrm{out}}^{\mathcal{D}}(\lambda + i0)$ is a zero-order elliptic Calder\'on--Zygmund boundary operator differing from the positive-definite operator $Q_{\mathrm{out}}^{\mathcal{D}}(0)$ (or $Q_{\mathrm{out}}^{\mathcal{D}}(i)$) by a compact operator on $\mathcal{G}_+^{1/2}$, it is Fredholm of index zero \cite{BehrndtHolzmannMas2020}, and injectivity implies bounded invertibility on $\mathcal{G}_+^{1/2}$.
\end{proof}

\begin{lemma}\label{lem:dirac_K_zeros}
For $|\lambda| > m$, the mid-factor
\[
K_{\mathcal{D}}(\lambda) := [Q_{\mathrm{int}}^{\mathcal{D}}(\lambda) + Q_{\mathrm{out}}^{\mathcal{D}}(\lambda + i0)]^{-1} : \mathcal{G}_+^{1/2} \to \mathcal{G}_+^{1/2}
\]
extends holomorphically across $(-\infty, -m) \cup (m, \infty)$, is injective away from $\sigma(\mathcal{D}_{\mathrm{int}})$, and vanishes precisely at the eigenvalues $\lambda_0 \in \sigma(\mathcal{D}_{\mathrm{int}}) \cap \bigl((-\infty, -m) \cup (m, \infty)\bigr)$ with matching multiplicities. Moreover, $\ker K_{\mathcal{D}}(\lambda_0)$ coincides with the space of complementary boundary traces $\{i \alpha_n P_- \varphi|_{\Gamma} : \varphi \in \ker(\mathcal{D}_{\mathrm{int}} - \lambda_0)\} \subset C^\infty(\Gamma; \mathcal{G}_+)$.
\end{lemma}

\begin{proof}
Away from $\sigma(\mathcal{D}_{\mathrm{int}})$, $Q_{\mathrm{int}}^{\mathcal{D}}(\lambda)$ is self-adjoint on $\mathcal{G}_+$ and $Q_{\mathrm{int}}^{\mathcal{D}}(\lambda) + Q_{\mathrm{out}}^{\mathcal{D}}(\lambda + i0)$ is Fredholm of index zero on $\mathcal{G}_+^{1/2}$ (since the interior and exterior Calder\'on projectors have principal symbols $\frac{1}{2}(I_4 \mp i \alpha_n \frac{\alpha \cdot \xi}{|\xi|})$, whose sum on $\mathcal{G}_+$ is elliptic of order $0$; see \cite{BehrndtHolzmannMas2020}, Lemma~3.4). Injectivity of $\Im Q_{\mathrm{out}}^{\mathcal{D}}(\lambda + i0)$ (Corollary~\ref{cor:dirac_ImQ}) therefore implies bounded invertibility of $Q_{\mathrm{int}}^{\mathcal{D}}(\lambda) + Q_{\mathrm{out}}^{\mathcal{D}}(\lambda + i0)$ on $\mathcal{G}_+^{1/2}$.

Near an eigenvalue $\lambda_0 \in \sigma(\mathcal{D}_{\mathrm{int}})$ ($|\lambda_0| > m$) of multiplicity $m_0$ with orthonormal eigenspinor basis $\{\varphi_0^1, \dots, \varphi_0^{m_0}\}$, the Weyl function expands as
\[
Q_{\mathrm{int}}^{\mathcal{D}}(\lambda) = \frac{B_0^{\mathcal{D}}}{\lambda_0 - \lambda} + \widetilde{Q}_{\mathrm{int}}^{\mathcal{D}}(\lambda), \qquad B_0^{\mathcal{D}} u := \sum_{s=1}^{m_0} \langle u, i\alpha_n P_- \varphi_0^s|_{\Gamma} \rangle_{\mathcal{G}_+} \, (i\alpha_n P_- \varphi_0^s|_{\Gamma}),
\]
where $\widetilde{Q}_{\mathrm{int}}^{\mathcal{D}}(\lambda) : \mathcal{G}_+^{1/2} \to \mathcal{G}_+^{1/2}$ is holomorphic near $\lambda_0$ and symmetric for real $\lambda$. If a linear combination $\Phi = \sum_{s=1}^{m_0} c_s \varphi_0^s$ satisfies $i\alpha_n P_- \Phi|_{\Gamma} = 0$, then since $P_+ \Phi|_{\Gamma} = 0$ by the MIT bag boundary condition, the full Cauchy trace $\Phi|_{\Gamma}$ vanishes on $\Gamma$. Unique continuation for $\mathcal{D}_{\mathrm{int}} - \lambda_0$ implies $\Phi \equiv 0$ in $\Omega_{\mathrm{int}}$, so $c_1 = \dots = c_{m_0} = 0$. Hence $H_0^{\mathcal{D}} := \operatorname{span}\{i\alpha_n P_- \varphi_0^s|_{\Gamma} : s = 1, \dots, m_0\} \subset C^\infty(\Gamma; \mathcal{G}_+)$ has dimension $m_0$, and $B_0^{\mathcal{D}}$ is invertible on $H_0^{\mathcal{D}}$.

Decomposing $\mathcal{G}_+^{1/2} = H_0^{\mathcal{D}} \oplus (H_0^{\mathcal{D}})^\perp$ and repeating the Schur-complement calculation \eqref{eq:block_Q}--\eqref{eq:schur_sol} word-for-word shows that $K_{\mathcal{D}}(\lambda)$ extends holomorphically across $\lambda_0$ with $\ker K_{\mathcal{D}}(\lambda_0) = H_0^{\mathcal{D}}$ of dimension $m_0$.
\end{proof}

\begin{definition}[Dirac quasi-zero of multiplicity $m_0$]\label{def:dirac_quasizero}
For $\lambda_0 \in \mathbb{R}$ with $|\lambda_0| > m$, we say that $\lambda_0$ is a \emph{quasi-zero of $T_{\mathcal{D}}(\lambda_0)$ of multiplicity at least $m_0$} if there exists an $m_0$-dimensional subspace $F \subset \mathcal{G}_+^{1/2}$ such that for every $f \in F$ there exists a sequence $\{e_j(f)\}_{j=1}^\infty \subset L_2(\Sigma; \Pi_{\pm}\mathbb{C}^4)$ satisfying
\[
T_{\mathcal{D}}(\lambda_0) e_j(f) \to 0 \quad \text{in } L_2(\Sigma; \Pi_{\pm}\mathbb{C}^4) \qquad \text{and} \qquad J_{\lambda_0}^{\mathcal{D}} e_j(f) \to f \quad \text{in } \mathcal{G}_+^{1/2}
\]
as $j \to \infty$. We say that $\lambda_0$ is a \emph{quasi-zero of $T_{\mathcal{D}}(\lambda_0)$ of multiplicity $m_0$} if $m_0$ is the largest integer with this property.
\end{definition}

\begin{theorem}[Real-energy Smilansky duality for the Dirac operator]\label{thm:smilansky_dirac}
Let $\lambda_0 \in \mathbb{R}$ with $|\lambda_0| > m$ and $m_0 \in \mathbb{N}_0$. Then $\lambda_0$ is an eigenvalue of $\mathcal{D}_{\mathrm{int}}$ of multiplicity $m_0$ if and only if $\lambda_0$ is a quasi-zero of $T_{\mathcal{D}}(\lambda_0)$ of multiplicity $m_0$. Moreover, if $\lambda_0$ is an actual vector zero of $T_{\mathcal{D}}(\lambda_0)$ with null space $E_0^{\mathcal{D}} := \ker T_{\mathcal{D}}(\lambda_0)$, then $F_0^{\mathcal{D}} := J_{\lambda_0}^{\mathcal{D}}(E_0^{\mathcal{D}}) \subset \ker K_{\mathcal{D}}(\lambda_0)$ is a subspace of dimension $\dim \ker T_{\mathcal{D}}(\lambda_0)$ satisfying Definition~\ref{def:dirac_quasizero} via constant sequences $e_j(f) \equiv e$ ($f = J_{\lambda_0}^{\mathcal{D}} e$), so
\[
\dim \ker T_{\mathcal{D}}(\lambda_0) \le \operatorname{mult}_{\sigma(\mathcal{D}_{\mathrm{int}})}(\lambda_0),
\]
with equality whenever $\ker K_{\mathcal{D}}(\lambda_0) \subset \ran(J_{\lambda_0}^{\mathcal{D}})$.
\end{theorem}

\begin{proof}
By Lemma~\ref{lem:dirac_J_inj} and the Hahn--Banach theorem, the Dirac Herglotz trace operator $J_{\lambda_0}^{\mathcal{D}} : L_2(\Sigma; \Pi_{\pm}\mathbb{C}^4) \to \mathcal{G}_+^{1/2}$ has dense range in $\mathcal{G}_+^{1/2}$. Combining this density with the factorization \eqref{eq:T_dirac}, the boundedness of $(J_{\lambda_0}^{\mathcal{D}})^+ K_{\mathcal{D}}(\lambda_0) : \mathcal{G}_+^{1/2} \to L_2(\Sigma; \Pi_{\pm}\mathbb{C}^4)$, the injectivity of $J_{\lambda_0}^{\mathcal{D}}$ and $(J_{\lambda_0}^{\mathcal{D}})^+$ (Lemma~\ref{lem:dirac_J_inj}), and the kernel characterization of $K_{\mathcal{D}}(\lambda_0)$ (Lemma~\ref{lem:dirac_K_zeros}), both implications and the exact-zero specialization follow by the exact same argument as in Theorem~\ref{thm:smilansky_neumann}.
\end{proof}

\begin{remark}[General first-order elliptic systems]\label{rem:general_first_order}
The proof of Theorem~\ref{thm:smilansky_dirac} relies only on three structural properties: (i) a self-adjoint boundary condition on $\Gamma$ yielding a Krein-type resolvent formula \eqref{eq:krein_dirac} in terms of interior and exterior boundary Weyl operators; (ii) the Plemelj factorization \eqref{eq:ImQ_dirac} of $\Im Q_{\mathrm{out}}(\lambda + i0)$ via Herglotz boundary trace operators; and (iii) the unique-continuation property for the elliptic system (ensured whenever the square of the operator is a second-order elliptic operator with scalar principal symbol, such as the Laplacian). Consequently, the exact same real-energy spectral duality holds for general first-order elliptic systems of Dirac type on complementary domains in $\mathbb{R}^d$ ($d \ge 2$).
\end{remark}

\section{Conclusion}

According to the lemmas of Section~3, the corollary at the end of Section~3, and the results of Sections~5 and~6, we establish a two-sided real-energy operator-theoretic formulation of the Smilansky spectral duality for both the Neumann Laplacian and the Dirac operator: a real energy $\lambda_0$ in the continuous spectrum is an eigenvalue of the interior problem of multiplicity $m$ if and only if $\lambda_0$ is a quasi-zero of the exterior $T$-matrix of multiplicity $m$ in the sense of boundary trace convergence (Definitions~\ref{def:quasizero} and~\ref{def:dirac_quasizero}), with actual vector zeros of the $T$-matrix occurring precisely when the boundary target subspace is chosen as the Herglotz image $J(\ker T)$ of the null space of $T$. This provides a unified Krein and Schur-complement proof of the real-energy Neumann Smilansky hypothesis in $\mathbb{R}^3$ (and any dimension $d \ge 2$) as well as its relativistic analogue for the Dirac operator.

\section*{Declaration of generative AI and AI-assisted technologies in the manuscript preparation process}

During the preparation of this work the author used Grok and Gemini in order to assist with the expansion and technical completion of proofs, literature checks, and LaTeX formatting. After using this tool the author reviewed and edited the content as needed and take full responsibility for the content of the published article.

\end{document}